\pdfoutput=1
\documentclass[prx,twocolumn,superscriptaddress,longbibliography,footinbib]{revtex4-2}

\usepackage[utf8]{inputenc}

\usepackage{graphicx}
\graphicspath{{./figures/}}

\usepackage{xr}

\usepackage[dvipsnames]{xcolor}
\definecolor{dark-blue}{rgb}{0,0.2,0.6}
\definecolor{darkpurple}{rgb}{0.42,0.05,0.55}	%

\usepackage{etoolbox}
\makeatletter
\pretocmd{\NAT@open}{\begingroup\color{\@citecolor}}{}{}
\apptocmd{\NAT@close}{\endgroup}{}{}
\makeatother

\usepackage{stix}
\DeclareMathAlphabet{\mathcal}{OMS}{cmsy}{m}{n}
\DeclareSymbolFont{CMAlt}{OMX}{cmex}{m}{n}
\DeclareMathSymbol{\sumop}{\mathop}{CMAlt}{"50}
\DeclareMathSymbol{\intop}{\mathop}{CMAlt}{"52}

\usepackage{amsmath}
\usepackage{mathtools}

\usepackage{upgreek}

\usepackage{xspace}

\usepackage[colorlinks,%
            pdfusetitle,%
            urlcolor=dark-blue,%
            citecolor=dark-blue,%
            linkcolor=dark-blue]{hyperref}

\newcommand{\ket}[1]{\ensuremath{\left|{#1}\right\rangle}}

\newcommand{\ybf}{\ensuremath{{^\text{171}\text{Yb}}}\xspace}

\newcommand{\tP}[1]{\ensuremath{{^3\text{P}_{#1}}}}
\newcommand{\tD}[1]{\ensuremath{{^3\text{D}_{#1}}}}
\newcommand{\sS}[1]{\ensuremath{{^1\text{S}_{#1}}}}
\newcommand{\sP}[1]{\ensuremath{{^1\text{P}_{#1}}}}

\newcommand{\mathunit}[1]{\ensuremath{\,#1}}
\newcommand{\asciimathunit}[1]{\ensuremath{\,\text{#1}}}

\newcommand{\um}{\mathunit{\upmu\text{m}}}
\newcommand{\nm}{\asciimathunit{nm}}

\newcommand{\s}{\asciimathunit{s}}
\newcommand{\ms}{\asciimathunit{ms}}
\newcommand{\us}{\mathunit{\upmu\text{s}}}

\newcommand{\MHz}{\asciimathunit{MHz}}
\newcommand{\kHz}{\asciimathunit{kHz}}

\newcommand{\uK}{\mathunit{\upmu\text{K}}}

\newcommand{\Gauss}{\asciimathunit{G}}

\newcommand{\subfigref}[2]{\hyperref[fig:#1]{\ref*{fig:#1}(#2)}}

\begin{document}

\title{A fermionic \ybf clock-magic microscope enabled by matter-wave refocusing}
\author{Ren\'e~A.~Villela}
\author{Er~Zu}
\author{Fabian~Maier}
\author{Jeremy~L.~Tanlimco}
\affiliation{Fakult{\"a}t f{\"u}r Physik, Ludwig-Maximilians-Universit{\"a}t, 80799 M{\"u}nchen, Germany}
\affiliation{Munich Center for Quantum Science and Technology (MCQST), 80799 M{\"u}nchen, Germany}
\affiliation{Max-Planck-Institut f{\"u}r Quantenoptik, 85748 Garching, Germany}

\author{Leonardo~Bezzo}
\altaffiliation[Present address: ]{ICFO -- Institut de Ci\`{e}ncies Fot\`{o}niques, The Barcelona Institute of Science and Technology, 08860 Castelldefels (Barcelona), Spain}

\author{Ronen~M.~Kroeze}
\altaffiliation[Present address: ]{QuEra Computing Inc., Boston, Massachusetts 02135, USA}

\affiliation{Fakult{\"a}t f{\"u}r Physik, Ludwig-Maximilians-Universit{\"a}t, 80799 M{\"u}nchen, Germany}
\affiliation{Munich Center for Quantum Science and Technology (MCQST), 80799 M{\"u}nchen, Germany}

\author{Monika~Aidelsburger}
\email{Monika.Aidelsburger@mpq.mpg.de}

\affiliation{Fakult{\"a}t f{\"u}r Physik, Ludwig-Maximilians-Universit{\"a}t, 80799 M{\"u}nchen, Germany}
\affiliation{Munich Center for Quantum Science and Technology (MCQST), 80799 M{\"u}nchen, Germany}
\affiliation{Max-Planck-Institut f{\"u}r Quantenoptik, 85748 Garching, Germany}

\date{\today}

\begin{abstract}
We demonstrate site-resolved imaging of fermionic \ybf in a clock-magic three-dimensional (3D) optical lattice with in-plane lattice constant $a\sim 380\nm$.
The entire preparation of ultracold fermions in a single 2D layer consists of direct laser cooling combined with matter-wave refocusing.
We load the atoms from a 3D magneto-optical trap on the $556\nm$ intercombination line into several planes of the 3D lattice and cool them with in-lattice molasses and with clock sideband cooling along the vertical axis.
Released into a tightly focused elliptical light sheet that acts as a matter-wave lens, sufficiently cold atoms refocus at its center after a quarter of the sheet's trap period.
Quenching the 3D lattice back on at that instant recaptures them into a single plane, and recooling along all three axes results in a 3D motional ground-state fraction of $0.95^{+0.05}_{-0.17}$.
Fluorescence imaging on the broad $399\nm$ \sS{0} $\to$ \sP{1} transition resolves single lattice sites, with simultaneous Raman sideband cooling on the $556\nm$ intercombination line under near-magic conditions for the optical pumping transition.
The on-site occupations are reconstructed with a fidelity of $99.82(2)\,\%$ per atom by a convolutional autoencoder trained on experimental snapshots without supervision, and we measure a pinning fidelity of $98.40(3)\,\%$ per $1\s$ exposure across a region of about $7000$ lattice sites.
Since the sample is cooled in the lattice rather than by evaporation, the same cooling could restore the motional ground state after imaging, so that atoms could be reused or replaced from a reservoir, paving the way to continuous fermionic quantum simulators.
\end{abstract}

\maketitle

\section{Introduction}  
Quantum gas microscopes have become a central tool for studying strongly correlated many-body states with single-atom, single-site resolution~\cite{Bakr_Quantum_2009,Sherson_Single-Atom-Resolved_2010,Gross_Quantum_2017,Gross_Quantum_2021}.
They enable the direct readout of observables inaccessible to conventional solid-state probes, such as spin and density correlations or full counting statistics.
Experiments with these microscopes have simulated paradigmatic many-body phenomena, including topological phases of matter~\cite{Cooper_Topological_2019,Leonard_Realization_2023,Kwan_Realization_2024}, lattice gauge theories~\cite{Halimeh_Cold-Atom_2025,Karch_Dynamical_2026,Wang_Coherent_2026}, out-of-equilibrium dynamics~\cite{Preiss_Strongly_2015,Abanin_Colloquium_2019,Wienand_Emergence_2024,Hur_Stability_2025} and the low-temperature phase diagram of the Fermi-Hubbard model~\cite{Mazurenko_Cold-Atom_2017,Bohrdt_Exploration_2021,Xu_Neutral-Atom_2025,Chalopin_Observation_2026}.
Recently, quantum gas microscopy has been extended to platforms as distinct as magnetic lanthanides~\cite{Su_Dipolar_2023} and fermions in the continuum~\cite{deJongh_Quantum_2025,Yao_Measuring_2025}.
With single-site resolution itself well established, the frontier is shifting toward the mode of operation, in particular how quickly a sample can be prepared and imaged~\cite{Su_Fast_2025} and whether many-body states can be assembled from individually controlled, laser-cooled atoms rather than reached collectively by evaporative cooling to quantum degeneracy~\cite{Spar_Realization_2022,Eckner_Assembling_2025,Jain_Programmable_2026}.

Quantum simulation platforms based on alkaline-earth-like atoms are particularly well suited to this mode of operation.
Their narrow optical transitions permit laser cooling deep into the motional ground state, and the long-lived clock state pair \sS{0} and \tP{0} offers the coherence that underpins today's most precise atomic clocks~\cite{Takamoto_Optical_2005,Ludlow_Optical_2015,McGrew_Atomic_2018,Aeppli_Clock_2024}.
In a lattice at the magic wavelength, both clock states experience identical trapping potentials~\cite{Barber_Optical_2008,Ye_Quantum_2008}, so that coherent interrogation remains possible for trapped as well as itinerant atoms.
Moreover, the momentum transfer of the clock laser provides a natural route to spin-orbit coupling and synthetic gauge fields, observed so far only through ensemble-averaged observables~\cite{Livi_Synthetic_2016,Kolkowitz_Spin-Orbit_2017}.
Augmented by tune-out wavelengths~\cite{Hohn_State-Dependent_2023,Hohn_Determining_2026,Heinz_State-Dependent_2020}, the clock states could further encode the matter and gauge degrees of freedom of lattice gauge theories~\cite{Surace_Ab_2023,DePaciani_Quantum_2026} or the itinerant and localized spins of a Kondo lattice~\cite{Amaricci_Engineering_2025,Riegger_Localized_2018,Maki_Pathway_2026}.
Reading out such systems atom by atom requires a microscope that operates in the clock-magic lattice itself, which has been demonstrated only for strontium, in both bosonic~\cite{Buob_Strontium_2024,Young_Tweezer-Programmable_2022} and fermionic~\cite{Gas-Ferrer_Spin-Resolved_2026} isotopes.
Additionally, quantum microscopy of bosonic ytterbium atoms has previously been realized in non-magic lattices~\cite{Yamamoto_Ytterbium_2016,Miranda_Site-Resolved_2015}.

\begin{figure}[h!]
    \centering
    \includegraphics{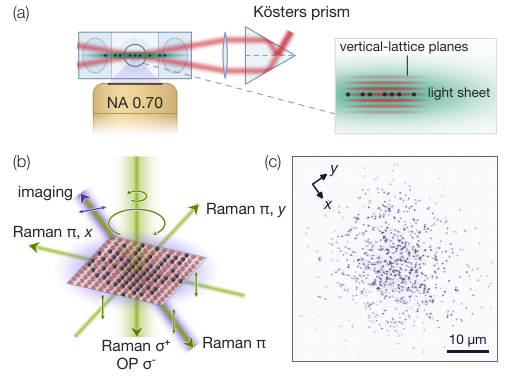}
    \caption{\textbf{The microscope setup.} (a) Side view: the objective (numerical aperture $\text{NA}=0.70$) sits below the cell and collects the fluorescence photons.
    A K\"{o}sters prism splits the vertical-lattice beam and a lens interferes the two beamlets, which sets the plane spacing $d=\lambda/(2\sin\theta)\approx2.2\um$, with $\lambda=759.3\nm$ the lattice wavelength and $\theta=9.75^\circ$ the half-angle at which the two beamlets cross.
    Inset: the vertical-lattice planes with the light sheet, and atoms (black dots) in a single plane.
    (b) Imaging and cooling beams: the imaging beam (purple), the four Raman beams (green, three in the horizontal plane, one vertical) and the $\sigma^-$ optical pumping beam, which copropagates with the vertical Raman beam.
    Arrowheads indicate the propagation direction, double arrows the linear polarization, and circular arrows $\sigma^\pm$.
    The atoms sit in the wells of the horizontal lattice, drawn as its potential.
    (c) A single fluorescence image of the atomic plane in the near-magic configuration.
    The arrows mark the horizontal lattice axes $x$ and $y$.
    Darker color indicates higher photon counts, here and in all fluorescence images.}
    \label{fig:Exp_apparatus}
\end{figure}

In this work, we realize site-resolved microscopy of ultracold fermionic \ybf in a clock-magic lattice (Fig.~\ref{fig:Exp_apparatus}).
Laser cooling in the lattice facilitates a matter-wave refocusing protocol that results in a single layer of atoms without the need for evaporative cooling.
During imaging, Raman sideband cooling (RSC) counteracts the heating from photon scattering.

The preparation of an image-ready single layer of atoms is a common challenge for lattice microscopes: loading a three-dimensional (3D) optical potential directly from a magneto-optical trap (MOT) populates many planes along the vertical direction, which prevents site-resolved imaging.
Established solutions follow three main strategies.
In the first, all but one layer are emptied by combining a spatially dependent detuning with a resonant push-out beam, a technique known as slicing~\cite{Sherson_Single-Atom-Resolved_2010,Hollrigl_Site-Selective_2026}, at the cost of discarding most of the loaded atoms.
In the second, a vertical lattice with tunable spacing is loaded at large spacing, where a single plane can be populated deterministically, and subsequently compressed~\cite{Parsons_Site-Resolved_2015,Ville_Loading_2017,Kwon_Site-Resolved_2022}; this avoids large atom loss but requires complex, interferometrically stable optics.
In the third, the vertical confinement is provided by a tightly focused light sheet~\cite{Buob_Strontium_2024,Yang_Site-Resolved_2021,Kwon_Site-Resolved_2022}, whose vertical waist of typically a few micrometers offers only a small capture volume, so that efficient loading requires a cold, dense sample, which is typically prepared by evaporative cooling.
The latter approach does not work for \ybf due to its near-vanishing intraspecies scattering length, which rules out direct evaporation.
Comparable samples can only be prepared using sympathetic cooling with a different ytterbium isotope~\cite{Taie_Realization_2010}, significantly increasing experimental complexity.

\begin{figure*}[t!]
    \centering
    \includegraphics{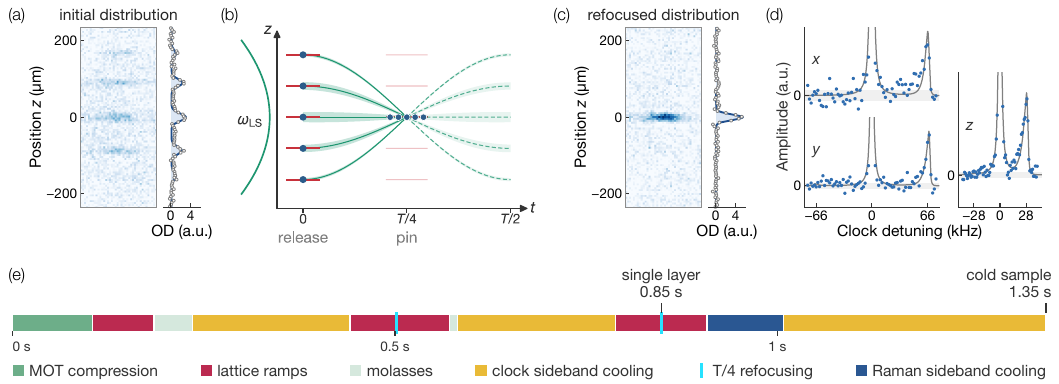}
    \caption{\textbf{Single-plane preparation with refocusing.} (a) Absorption imaging after matter-wave magnification reveals the population distribution across vertical layers prior to refocusing.
    Here, $z$ is the position in the magnified image, and the profile on the right is the optical density (OD) integrated along the horizontal axis.
    The images in (a) and (c) are each averaged over 100 repetitions.
    (b) Schematic of the refocusing in the harmonic approximation of the sheet, with vertical trap frequency $\omega_\text{LS}$ and period $T=2\pi/\omega_\text{LS}$.
    Each layer $k$, released at rest from its plane position $z_k$, follows $z_k\cos(\omega_\text{LS}t)$.
    The band widths at release scale with the layer populations of (a), and at $T/4$ the bands add up to the measured width of the refocused layer in (c).
    The anharmonicity of the sheet and the momentum spread of the atoms are left out for clarity.
    $t=0$ and $t=T/4$ mark the release from the lattice and the quench back on that pins the atoms in the single plane.
    Dashed lines continue the motion to $T/2$, as if the atoms were not pinned.
    (c) Layer populations after the refocusing, measured as in (a).
    Solid lines in (a) and (c) are fits of a comb of Gaussians, one per layer.
    (d) Sideband spectra on the clock transition for thermometry of the cold sample after refocusing and subsequent recooling, along the two horizontal axes ($x$, $y$, offset vertically) and the vertical axis ($z$).
    Gray curves are fits of a Lorentzian carrier and two asymmetric Voigt sidebands~\cite{SM}, and the shaded areas indicate the noise floor.
    The imbalance between the sidebands gives a 3D ground-state fraction of $0.95^{+0.05}_{-0.17}$, from a maximum-likelihood estimate on the spectra of the three axes.
    Each spectrum is averaged over 10 repetitions.
    (e) Experimental sequence, with the time counted from the start of the compression of the MOT.
    The cyan lines mark the two $T/4=188\us$ refocusing steps, drawn wider than to scale, and a full round of cooling and refocusing takes less than $0.4\s$, dominated by the clock sideband cooling.
    A pinned single layer is reached at $0.85\s$ and the recooled sample at $1.35\s$ after the loading of the MOT, which itself lasts between tens and hundreds of milliseconds depending on the target atom number.}
    \label{fig:refocusing}
\end{figure*}

Our preparation protocol overcomes these limitations.
Drawing inspiration from position-to-momentum mapping in matter-wave optics~\cite{Asteria_Quantum_2021}, we collapse the multi-plane distribution of the directly loaded lattice onto a single layer by releasing the atoms into an auxiliary light sheet (Fig.~\ref{fig:Exp_apparatus}) and pinning them in place by quenching the lattice back on after a quarter-period evolution of only $188\us$ (Fig.~\ref{fig:refocusing} and Sec.~\ref{sec:preparation}).
This process retains the atoms initially captured in the undesired layers.
Resolved sideband cooling on the clock transition~\cite{Nemitz_Frequency_2016,Zhang_Subrecoil_2022,Kroeze_Isotope-Agnostic_2025} reaches temperatures low enough for refocusing.
With two rounds of cooling and refocusing, and a final recooling of the single layer to the motional ground state, the full preparation takes $1.35\s$ after MOT loading.

After preparing a single layer of ultracold \ybf atoms, we perform fluorescence imaging on the broad \sS{0} $\to$ \sP{1} transition at $399\nm$.
Imaging at the diffraction limit in the small lattice spacing of $\sim\!380\nm$ requires this short-wavelength transition, but its high scattering rate results in significant heating.
We counteract this with continuous RSC on the \sS{0} $\to$ \tP{1} intercombination line at $556\nm$ during imaging (Sec.~\ref{sec:imaging}).
This technique is more broadly applicable than earlier ytterbium implementations, which required either trap frequencies exceeding the linewidth of the intercombination line~\cite{Yamamoto_Ytterbium_2016} or a trapping wavelength chosen to maximize fluorescence without cooling~\cite{Miranda_Site-Resolved_2015}, with the constraint that RSC only works for the nuclear-spinful fermionic isotopes.

The microscope images obtained in this manner are processed into site occupation maps with a convolutional autoencoder trained on experimental images, without supervision~\cite{Impertro_Unsupervised_2023}.
We measure a pinning fidelity of $98.40(3)\,\%$ per $1\s$ exposure across a region of about $7000$ lattice sites [Fig.~\subfigref{Imaging}{c}] by comparing eight successive exposures, with $0.83(3)\,\%$ loss and $0.77(2)\,\%$ hopping (Sec.~\ref{sec:reconstruction}).
Reaching such a large region requires uniform cooling across the cloud.
The lattice is magic for the clock transition but, in general, not for the intercombination line, so it shifts the optical pumping transition of RSC by an amount that varies with the local lattice intensity.
Tilting the magnetic field to a near-magic angle~\cite{Lis_Midcircuit_2023} with respect to the lattice polarization makes this shift nearly uniform across the cloud.
Away from this condition, uniform pinning covers only about $700$ sites (Sec.~\ref{sec:fov}).

Taken together, these techniques realize a site-resolved fermionic microscope that operates in the clock-magic lattice and relies on laser cooling alone, from the preparation of the layer to the imaging itself.
Because the atoms are cooled in the lattice and stay on their sites over successive exposures, the same toolbox already contains the ingredients for continuous operation.

\section{Evaporation-free preparation of a single layer by matter-wave refocusing}
\label{sec:preparation}
The experiment starts by loading \ybf atoms directly from a 3D MOT into a clock-magic optical lattice at $759.3\nm$~\cite{Barber_Optical_2008,Lemke_Spin_2009}.
The lattice geometry consists of a pair of retro-reflected beams along the horizontal axes $x$ and $y$, while the vertical confinement is provided by a shallow-angle interference lattice~\cite{Hohn_Determining_2026}, as depicted in Fig.~\ref{fig:Exp_apparatus}.
All three lattices are linearly polarized along the vertical $z$ axis, which realizing a near-magic angle requires.
In this polarization configuration, we first capture the atoms in the two horizontal lattices alone, at trap frequencies of $(\omega_x,\omega_y)= 2\pi\times(65, 72)\kHz$, and then ramp all three lattices up to $(\omega_x,\omega_y,\omega_z)= 2\pi\times(152, 182, 54)\kHz$~\cite{SM}.
This loading sequence populates several layers of the vertical lattice [Fig.~\subfigref{refocusing}{a}].

To combine these layers into one, we cool the atoms and release them into an auxiliary light sheet, which acts as a matter-wave lens.
In the harmonic approximation, evolving for a quarter period in the sheet maps initial position to final momentum and initial momentum to final position.
Atoms released at rest in any layer therefore reach the center of the sheet [Fig.~\subfigref{refocusing}{b}], while an initial momentum spread becomes a position spread, semiclassically given by:
\begin{equation}
    \sigma_z = \sqrt{2\bar{n}_z+1}\,\frac{1}{\omega_\mathrm{LS}}\sqrt{\frac{\hbar\omega_z}{2m}},
\end{equation}
where $\bar{n}_z$ is the mean motional quantum number initially in the vertical lattice, $\omega_z$ is the trap frequency of the vertical lattice from which the atoms are released, $\omega_\mathrm{LS}$ is the trap frequency of the light sheet, and $m$ is the atomic mass.
For successful refocusing, this spread needs to stay well below half of the $2.2\um$ inter-layer spacing (Fig.~\ref{fig:Exp_apparatus}), so minimizing $\bar{n}_z$ is critical~\cite{SM}.

We perform two stages of cooling prior to the matter-wave refocusing [Fig.~\subfigref{refocusing}{e}].
First, we perform in-lattice molasses cooling on the intercombination line at $556\nm$, which cools the atoms to approximately $10\uK$ along the vertical axis~\cite{SM}.
We then lower the lattice to trap frequencies of $2\pi\times(69, 75, 37)\kHz$ in $10\ms$ and perform resolved sideband cooling on the clock transition (clock sideband cooling, CSC) along the vertical axis, which cools the atoms to a motional state with $\bar{n}_z=0.9(1)$~\cite{SM}.
The frequency of the cooling pulses is swept to account for variation of the trap frequency along $z$ over the 3D lattice~\cite{Kroeze_Isotope-Agnostic_2025}.
While CSC also works with atoms loaded directly after the MOT, the initial stage of molasses cooling reduces the CSC cycles needed to achieve the target temperature for refocusing, minimizing atom loss caused by residual decay into the \tP{2} state~\cite{Dzuba_Dynamic_2010} during the repumping step of the CSC via \tD{1}~\cite{Kroeze_Isotope-Agnostic_2025}.

Once the atoms are cooled, we adiabatically ramp the vertical lattice down to a trap depth of $\approx\!14\uK$ over $50\ms$, where $\omega_z\approx2\pi\times8\kHz$~\cite{SM}.
The lower $\omega_z$ reduces the momentum spread of the atoms at release, and with it the position spread after the quarter period, to $\sigma_z\approx0.6\um$ for $\bar{n}_z=0.9$~\cite{SM}.
During this ramp, we also turn off the two horizontal lattice beams, whose Gaussian envelopes would otherwise add a vertical confinement that varies across the plane.
The slow turn-off further ensures small in-plane velocities, so the cloud stays in place during the refocusing.
Subsequently, the atoms are released into the $\lambda_\text{LS}=532\nm$ light sheet with vertical and horizontal waists $w_\text{V} = 13\um, w_\text{H}=50\um$, respectively.
This results in a confining potential with a vertical trap frequency of $\omega_\text{LS}=2\pi\times1.33\kHz$, in which the atoms evolve for a quarter of the sheet period, $T/4=188\us$~\cite{SM}.
At that time, we quench the 3D lattice back on to the trap frequencies it had after loading, $(\omega_x,\omega_y,\omega_z)=2\pi\times(152, 182, 54)\kHz$, which pins the atoms in place [Fig.~\subfigref{refocusing}{b}].
After a single round of refocusing, some atoms are still outside the central layer, for two reasons.
First, with $\sigma_z\approx0.6\um$, about $8\,\%$ of the atoms end up more than half a layer spacing from the center and land in a neighboring layer, even those released in the central layer.
Second, the anharmonicity of the light sheet makes atoms that start farther from the center refocus at a later time.
We calculate that, for atoms released two layers from the center, these effects together leave about a quarter of them outside the central layer~\cite{SM}.
A light sheet with less anharmonicity and a higher trap frequency would reduce both effects, but would require more laser power.
Instead, we repeat the matter-wave refocusing protocol, including molasses and CSC [Fig.~\subfigref{refocusing}{e}].
After the first round, nearly all atoms are in the central layer or next to it, where the sheet is almost harmonic, so the second round removes most of the error from the anharmonicity and leaves the position spread as the main limit.
For a well-aligned sheet, the calculated fraction of atoms in the central layer increases from about $30\,\%$ [Fig.~\subfigref{refocusing}{a}] to about $88\,\%$ after the first round and $92\,\%$ after the second, the most that the position spread allows.

To characterize the refocusing fidelity, we perform absorption imaging from the side after matter-wave magnification~\cite{Asteria_Quantum_2021}.
The magnification protocol is a simple modification of the refocusing sequence, where instead of quenching the 3D lattice back on after the $T/4$ evolution, we suddenly switch off the light sheet and the atoms undergo free expansion for a time of flight of $t_\text{TOF}=5\ms$, which magnifies the initial real-space distribution by a factor of $\omega_\text{LS} t_\text{TOF} \approx 40$.
Using this magnification technique, we observe the collapse of the multi-plane distribution shown in Fig.~\subfigref{refocusing}{a} into a single layer [Fig.~\subfigref{refocusing}{c}].
We fit a comb of variably spaced Gaussians of common width to the projected optical density, with one amplitude per layer.
Bootstrapping of this fit over the experimental repetitions places $95^{+5}_{-6}\,\%$ of the atoms in the central layer, in agreement with the calculated $92\,\%$~\cite{SM}.

The efficacy of the refocusing protocol depends on the position of the sheet relative to the central layer of the vertical lattice, whose position is set by the relative phase of the two interfering beams that form the lattice.
The system is passively stable since these two beams are derived from a single laser source and split by a single optical element.
Nonetheless, to control the relative phase precisely, we can tune the optical path length of one of the beams by tilting an optical flat using a motorized mount.
The position of the sheet relative to the lattice can be adjusted with a motorized mirror mount in the former's beam path, and the alignment is characterized by studying the sloshing dynamics of the atoms in the sheet, as explained in the Supplemental Material~\cite{SM}.

After refocusing, the single layer is hot, since the quarter-period evolution converts the initial layer positions into motional excitations, and requires recooling.
The procedure is analogous to the one described above, with three exceptions: RSC on the intercombination line (Sec.~\ref{sec:imaging}) takes the place of the molasses, CSC now addresses all three axes, and the vertical sideband cooling is carried out at a single frequency, since the layer-to-layer sideband inhomogeneity is no longer present.
This preparation protocol results in a single layer of \ybf atoms that is cooled to a 3D ground-state fraction of $0.95^{+0.05}_{-0.17}$, as probed via clock sideband spectroscopy [Fig.~\subfigref{refocusing}{d}].
Its uncertainty is set by the signal-to-noise ratio on the red sideband, which lies within the noise floor.
The analysis is described in the Supplemental Material~\cite{SM}.

\section{Imaging and reconstruction}

\begin{figure*}[t!]
    \centering
    \includegraphics{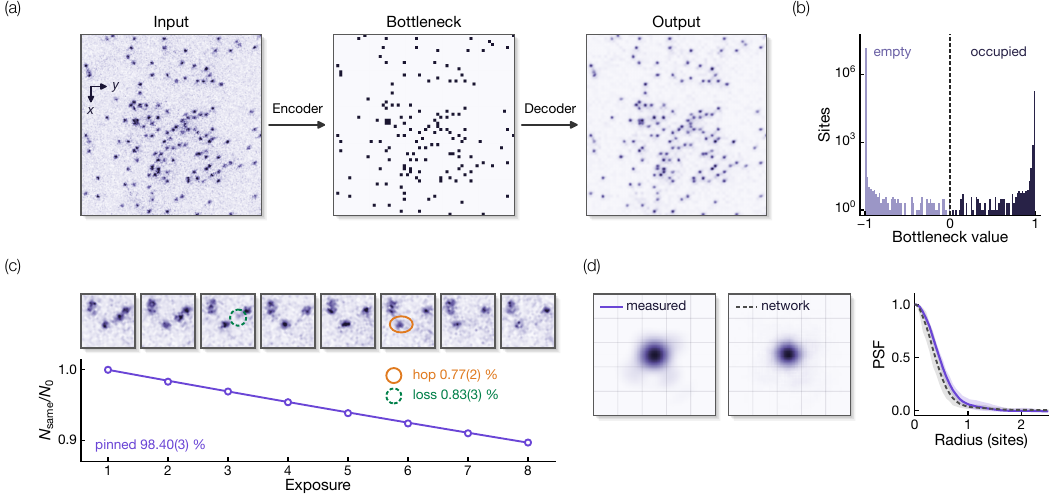}
    \caption{\textbf{Neural-network-assisted reconstruction.} (a) The convolutional autoencoder applied to the central $60\times60$ sites of a single exposure.
    We resample the input image along the lattice axes $x$ and $y$ (arrows).
    The encoder projects it into a bottleneck with one cell per site, and the decoder turns the bottleneck into an output image.
    (b) Histogram of the bottleneck values over all sites of all $1200$ images ($150$ samples, eight exposures each); note the logarithmic scale.
    We count the sites with a positive value (to the right of the dashed line) as occupied.
    (c) Eight successive exposures of the same $8\times8$ sites, in which one atom is lost (dashed circle) and one hops to a neighboring site (ellipse).
    Below, the fraction $N_\mathrm{same}/N_0$ of the atoms of the first exposure that are still on their initial site, over the region of uniform pinning; the error bars (standard error of the mean) are smaller than the symbols.
    The line is an exponential fit.
    Inset numbers are the pinning fidelity and the hopping and loss rates per atom and exposure.
    (d) Point spread function (PSF) in the resampled images: the average over isolated atoms (measured) and the image the decoder returns for a single occupied site (network), each over $5\times5$ sites as indicated by the grid.
    Right: the azimuthal average of each about its peak, normalized to the peak.
    At each radius, the shaded band spans the full range of the PSF over the azimuthal angle.}
    \label{fig:Imaging}
\end{figure*}

\subsection{Fluorescence and Raman sideband cooling}
\label{sec:imaging}

Fluorescence imaging uses a $399\nm$ beam about $2\Gamma$ below the bare \sS{0} $\to$ \sP{1} resonance, i.e.\ with no magnetic field and no lattice light.
Here $\Gamma=2\pi\times29\MHz$ is the natural linewidth.
In the deep lattice the resonance is shifted and varies across the cloud, so we set the imaging frequency empirically, by maximizing the photons collected per atom.
To maximize the photon collection efficiency, we polarize the imaging beam linearly in the horizontal plane, so that the atoms radiate preferentially along the vertical axis, into the objective~\cite{Cooper_Alkaline-Earth_2018}.

To counteract the heating introduced by scattering of $399\nm$ photons, we continuously apply RSC~\cite{Hamann_Resolved-Sideband_1998,Kerman_Beyond_2000,Cheuk_Quantum-Gas_2015,Parsons_Site-Resolved_2015} on the intercombination line during imaging, with the lattice raised to $(\omega_x,\omega_y,\omega_z)=2\pi\times(188, 182, 54)\kHz$~\cite{SM}.
The Raman beam geometry consists of four beams [Fig.~\subfigref{Exp_apparatus}{b}]: in the horizontal plane, two of them are roughly co-propagating with the horizontal lattice beams, while a third one is counter-propagating with the imaging beam, which is at an angle of 45$^\circ$ with respect to the horizontal lattice beams.
The fourth Raman beam comes from the vertical direction.
The optical pumping step of RSC is performed by an additional $\sigma^-$-polarized beam coupling \sS{0} $\ket{m_F=+1/2} \to$ \tP{1} $\ket{F'=3/2,m_{F'}=-1/2}$ [Fig.~\subfigref{OP_dependence}{a}] and co-propagating with the vertical Raman beam.
We choose its detuning $\delta=-2\pi\times19.5\MHz$ from the bare \sS{0} $\to$ \tP{1} ($F'=3/2$) transition to maximize the pinning fidelity.
A $30\Gauss$ magnetic field, tilted by $15^\circ$ from the vertical polarization of the lattice beams, defines the quantization axis.
This tilt gives a near-magic condition for this optical pumping transition~\cite{Lis_Midcircuit_2023} (Sec.~\ref{sec:fov}).

A custom high-NA objective below the octagonal glass cell collects the fluorescence photons [Fig.~\subfigref{Exp_apparatus}{a}].
We illuminate the atoms for $1\s$ per exposure and collect about $130$ photons per atom at the camera~\cite{SM}.
We measure the imaging magnification and point spread function (PSF) from the atoms themselves, with no separate optical calibration.
Several images of dilute samples, with fillings of $2.2\,\%$ across the imaged region and up to about $10\,\%$ in the center, yield the lattice vectors, and isolated atoms give the PSF.
Fitting a pixel-integrated Airy disk to the PSF on the raw camera frames gives an Airy radius of about $370\nm$, close to one lattice site, and an effective NA of $0.66(1)$~\cite{SM}.

\subsection{Neural-network-assisted image reconstruction and pinning fidelity}
\label{sec:reconstruction}
Single-site imaging requires assigning an occupation to every lattice site.
All quantities we report, such as the pinning fidelity and the loss rates, build on this assignment and its fidelity.
The occupations are effectively binary: as we work with dilute samples, double occupancies are generally rare, and we expect atom pairs to be lost due to light-assisted collisions early in the exposure~\cite{Takasu_Photoassociation_2004,Norcia_Microscopic_2018,Miranda_Site-Resolved_2015,Yamamoto_Ytterbium_2016}.
The difficulty of reconstruction is set by the ratio between the imaging resolution and the lattice spacing, here $\beta=r_\mathrm{Airy}/a=0.97(1)$~\cite{Impertro_Unsupervised_2023}.
At this ratio, the spillover of the PSF onto the neighboring sites is significant, so a simple threshold discrimination fails.
Reconstruction instead requires fitting each image with PSFs placed on the lattice sites~\cite{Sherson_Single-Atom-Resolved_2010,Haller_Single-Atom_2015,Alberti_Super-Resolution_2016}, deconvolving it with the measured PSF before thresholding~\cite{Cheuk_Quantum-Gas_2015,Yamamoto_Ytterbium_2016,LaRooij_Comparative_2023,Buob_Strontium_2024}, or assigning the occupations with a convolutional neural network~\cite{Picard_Deep_2020,Impertro_Unsupervised_2023}.

We adopt the neural-network approach, using a convolutional autoencoder similar to the one introduced in Ref.~\cite{Impertro_Unsupervised_2023}.
Its training is unsupervised and uses experimental images alone~\cite{SM}, without occupation labels, simulated images, or a model of the imaging system.
After determining the phase offset of the lattice along both directions in-plane, we resample each image along the lattice vectors~\cite{SM}.
The encoder maps the resampled image into a bottleneck with one cell per lattice site, and the decoder turns the bottleneck into an output image [Fig.~\subfigref{Imaging}{a}].
The autoencoder's loss function compares the output with the input alone, so no occupation label enters the training, and a regularization term drives the bottleneck toward binary values.
We count a site as occupied when its bottleneck value is positive [Fig.~\subfigref{Imaging}{b}].
Although no model of the imaging system enters the training, the image that the trained decoder returns for a single occupied site is close to the measured PSF [Fig.~\subfigref{Imaging}{d}].

To measure the pinning fidelity during imaging, we take eight successive exposures of the same sample, i.e.\ the recooled single layer of Sec.~\ref{sec:preparation}, and reconstruct each.
Between consecutive images, an atom that stays on its site is pinned, an atom appearing on a previously empty site counts as a hop, and the net drop in atom number is the loss~\cite{SM}.
The pinning fidelity stays within one percentage point of its value at the center over about $7000$ lattice sites~\cite{SM}, which we call the region of uniform pinning (Sec.~\ref{sec:fov}).
Over this region we find a pinning fidelity of $98.40(3)\,\%$ per exposure, the remainder divided between loss at $0.83(3)\,\%$ and hopping at $0.77(2)\,\%$ [Fig.~\subfigref{Imaging}{c}].
Of the atoms detected in the first exposure, $89.7(2)\,\%$ are still on their initial site in the eighth [Fig.~\subfigref{Imaging}{c}].
Following Ref.~\cite{Impertro_Unsupervised_2023}, we quantify the reconstruction fidelity by comparing the occupations reconstructed from different images of the same sample.
Hopping and loss make these differences accumulate from image to image, whereas reconstruction errors do not.
Separating the two gives a reconstruction fidelity of $99.82(2)\,\%$ per atom and exposure~\cite{SM}.
The full reconstruction takes a small fraction of the $1\s$ exposure~\cite{SM}.

\section{Region of uniform pinning and the optical pumping light shift}
\label{sec:fov}

\begin{figure}[h!]
    \centering
    \includegraphics{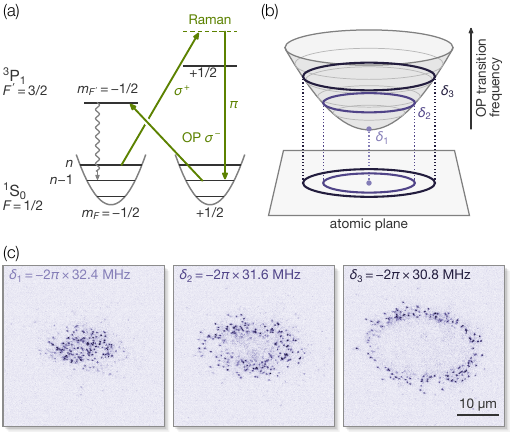}
    \caption{\textbf{Spatial dependence of the cooling efficiency in the non-magic configuration.} (a) Raman sideband cooling cycle, where $n$ is the motional quantum number along one axis.
    The Raman beams, blue-detuned from \tP{1} ($F'=3/2$), transfer atoms from \sS{0} $\ket{m_F=-1/2,n}$ to $\ket{m_F=+1/2,n-1}$.
    The optical pumping (OP) light excites them to \tP{1} $\ket{F'=3/2,m_{F'}=-1/2}$, from which they can decay to \sS{0} $\ket{m_F=-1/2,n-1}$ (wavy arrow).
    (b) Frequency of the OP transition across the atomic plane, with the field perpendicular to the polarizations of all three lattices (Sec.~\ref{sec:fov}).
    For this field direction, it is lowest at the center, where the lattice light shifts it most, and constant along ellipses.
    The dot and the colored contours mark where the cooling works at the detunings $\delta_1$ to $\delta_3$ of (c).
    (c) Single fluorescence images, one at each detuning $\delta$ of the OP light from the bare transition.
    Only atoms near the corresponding contour of constant frequency are cooled sufficiently well to survive each exposure.
    At $\delta_1$, the fluorescence fills the center.
    At $\delta_2$ it forms a ring, and the ring is larger at $\delta_3$.
    Scale bar $10\um$, for all images.}
    \label{fig:OP_dependence}
\end{figure}

The size of the region of uniform pinning depends on how evenly RSC cools the atoms.
In the clock-magic lattice, the differential light shift of the \sS{0} $\to$ \tP{1} intercombination line follows the local lattice intensity, so the cooling efficiency, and with it the pinning fidelity, can vary across the plane.
Above, a so-called triple-magic condition was achieved by balancing the scalar and tensor polarizabilities of the \tP{1} state by tuning the angle between the quantization axis and the polarization of the lattice beams~\cite{Lis_Midcircuit_2023,Hohn_Determining_2026,Norcia_Microscopic_2018,Boyd_Nuclear_2007}.
With all three lattices polarized along the vertical $z$ axis, their polarizations are parallel, so a single tilt of the field satisfies the magic angle condition for every beam.
With the field at approximately $17^\circ$ to the polarization, the transition to \tP{1} $\ket{F'=3/2,m_{F'}=-1/2}$ driven by the optical pumping becomes insensitive to the lattice intensity to first order~\cite{Lis_Midcircuit_2023}.
Scanning the optical pumping frequency at different field angles, we find the highest pinning fidelity at $15^\circ$, where we operate.
In this near-magic condition, the calculated light shift is nearly uniform across the cloud, so a single optical pumping frequency can maximize the pinning fidelity everywhere.
Atoms are then visible over the whole cloud [Fig.~\subfigref{Exp_apparatus}{c}], and the pinning fidelity stays uniform over the region of about $7000$ sites of Sec.~\ref{sec:reconstruction}.

For comparison, we characterize one of the many possible non-magic configurations.
This quantifies the benefit of the near-magic condition and, at the same time, turns the optical pumping light shift into an in-situ probe of the lattice potential~\cite{Park_Cavity-Enhanced_2022,Buob_Strontium_2024}.
In this configuration, the $30\Gauss$ field points along the
vertical direction, and all three lattices are linearly polarized in the $xy$ plane.
Since these polarizations are not parallel, no direction of the magnetic field satisfies the magic condition for all three lattices at once.
Thus, the calculated differential light shift on the \sS{0} $\to$ \tP{1} transition spans several MHz across the plane~[Fig.~\subfigref{OP_dependence}{b}], much larger than the $182\kHz$ linewidth.
Each optical pumping frequency then cools efficiently only near one contour of constant light shift, and only the atoms there survive the exposure [Fig.~\subfigref{OP_dependence}{c}].
The fluorescence fills the center at an optical pumping detuning of $\delta=-2\pi\times32.4\MHz$ and forms rings that grow with $\delta$, so the images make the spatial profile of the light shift directly visible.
Because the light shift varies by tens of linewidths across this region, no single optical pumping frequency can maximize the pinning fidelity everywhere.
To check that the imaged region does not reflect where the atoms are loaded, we also image this configuration with molasses cooling, the imaging scheme used in our earlier work~\cite{Hohn_Determining_2026,Kroeze_Isotope-Agnostic_2025}.
Atoms are then accurately imaged across the whole lattice region, of which RSC addresses only a fraction.

We measure the pinning fidelity in this configuration as in Sec.~\ref{sec:reconstruction}, at $\delta=-2\pi\times32.5\MHz$, close to the first image of Fig.~\subfigref{OP_dependence}{c}, and with a dedicated network trained for this configuration~\cite{SM}.
For this measurement we perform molasses cooling after the single-layer preparation and immediately perform imaging.
The pinning fidelity is roughly constant around the center and falls toward the edge of the imaged region, as the light shift relative to the center grows~\cite{SM}.
Further out, the cooling is too weak for the atoms to survive the exposure, and none appear in the images.
By the criterion of Sec.~\ref{sec:reconstruction}, the region of uniform pinning covers only about $700$ sites~\cite{SM}, with a pinning fidelity of $96.0(2)\,\%$ per $1\s$ exposure, $2.7(2)\,\%$ loss and $1.3(1)\,\%$ hopping.
This region is ten times smaller than in the near-magic configuration, and both loss and hopping exceed the near-magic values of $0.83(3)\,\%$ and $0.77(2)\,\%$.

\section{Conclusion and outlook}
We have realized a fermionic \ybf clock-magic microscope based solely on laser cooling, from the MOT to single-plane loading and site-resolved imaging.
A single layer is prepared by matter-wave refocusing of the directly loaded multi-plane sample.
After recooling, the atoms occupy the 3D motional ground state with a fraction of $0.95^{+0.05}_{-0.17}$, only $1.35\s$ after MOT loading.
Using a near-magic condition for the optical pumping of RSC, we obtain a pinning fidelity of $98.40(3)\,\%$ per exposure over roughly $7000$ sites, and a convolutional autoencoder translates the fluorescence images into site occupations.

Direct ground-state cooling in the lattice, as demonstrated here, enables the assembly of many-body states from individually controlled atoms~\cite{Spar_Realization_2022,Yan_Two-Dimensional_2022,Young_atomic_2024,Eckner_Assembling_2025,Jain_Programmable_2026}.
Imaging, rearrangement with optical tweezers, recooling and evolution can then alternate on a single sample.
Sequential imaging of the same sample, with recooling in between, has recently enabled quantum-walk measurements with single bosonic atoms~\cite{Yamamoto_Quantum-Walk_2026}.
Local control over individual atoms further allows digital operations to be embedded in the analog evolution of a quantum simulator~\cite{Daley_Practical_2022,Gonzalez-Cuadra_Fermionic_2023}.
Together with the nuclear spin $I=1/2$, the two clock states give every \ybf atom four long-lived internal states.
Since the clock-magic lattice preserves the coherence between the clock states while the atoms tunnel, these four states can be manipulated during the many-body dynamics.
This opens a route to interferometric probes of quantum many-body systems~\cite{Knap_Probing_2013,Roberts_Manybody_2024,Karch_Probing_2025} and to measurement protocols that use controlled dynamics as part of the measurement itself~\cite{Eckner_Realizing_2023,Allen_Quantum_2025,Khan_Quantum_2026}.
The clock transition also provides a coherent interface between internal states and motion, connecting the platform to quantum optics with matter waves~\cite{Gonzalez-Tudela_Markovian_2017,Krinner_Spontaneous_2018,Windt_Fermionic_2024}.

Cycles of imaging, recooling and evolution on a single sample are ultimately limited by the atoms lost in each exposure.
With the losses replenished from a reservoir, as continuously operated atom arrays already demonstrate~\cite{Norcia_Iterative_2024,Gyger_Continuous_2024,Chiu_Continuous_2025}, the toolbox of this work would support continuous quantum gas microscopy of fermionic many-body systems.

\begin{acknowledgments}
We thank Tim H\"ohn, Etienne Staub and Nelson Darkwah Oppong for early contributions to the experiment and Nikolas Liebster for fruitful discussions about the neural network training.
This project has received funding from the Deutsche Forschungsgemeinschaft (DFG, German Research Foundation) under Germany's Excellence Strategy – EXC-2111 – 390814868 (MCQST), via Research Unit FOR5522 under project number 499180199, via Research Unit FOR5688 under project number 521530974, via the QuantERA projects DYNAMITE (project number 499183856) and QUASIMODO (project number 583931725), and via the German-Israeli Project Cooperation (DFG-ISF) under project number 561188949.
We further acknowledge funding from the European Research Council (ERC) under the European Union's Horizon 2020 research and innovation program (grant agreement No.~803047), from the German Federal Ministry of Education and Research (BMBF) via the funding program quantum technologies – from basic research to market (contract number 13N15895 FermiQP) and from the Initiative Munich Quantum Valley from the State Ministry for Science and the Arts as part of the High-Tech Agenda Plus of the Bavarian State Government.
This work has further received funding under Horizon Europe programme HORIZON-CL4-2022-QUANTUM-02-SGA via the project 101113690 (PASQuanS2.1).
R. M. K. acknowledges support from the Alexander von Humboldt Stiftung.
\end{acknowledgments}

\section*{Data availability}
The data that support the findings of this article are available from the corresponding author upon reasonable request.

\nocite{Appel_Versatile_2009,Bezzo_Towards_2024,Kroeze_Yb_2025,Lam_Numba_2015,Kingma_Adam_2017,Bates_Nonlinear_1988}
\bibliography{references_clean}

\end{document}

\title{{\small Supplementary Material} \\A fermionic \ybf clock-magic microscope enabled by matter-wave refocusing}

\maketitle

\renewcommand{\thefigure}{S\arabic{figure}}
\renewcommand{\theHfigure}{S\arabic{figure}} %
\renewcommand{\theequation}{S.\arabic{equation}}
\renewcommand{\thesection}{S.\Roman{section}}
\renewcommand{\thetable}{S\arabic{table}}

{\small \tableofcontents}
\section{Experimental sequence}
\label{sec:sequence}
\begin{figure*}[t]
    \centering
    \includegraphics{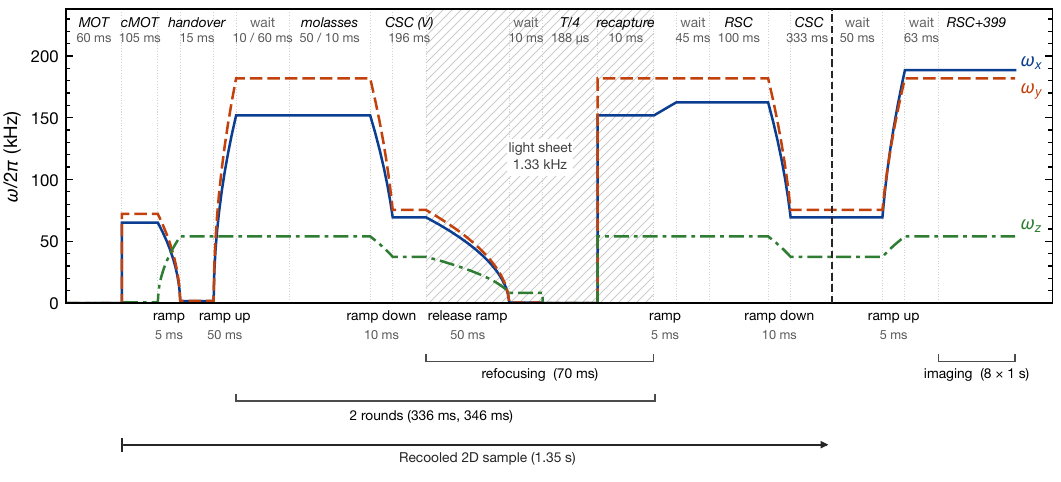}
    \caption{\textbf{Microscope imaging sequence.} Illustration of trap frequencies $\omega_x/2\pi$, $\omega_y/2\pi$ (horizontal lattices) and $\omega_z/2\pi$ (vertical lattice) during the sequence used for microscope imaging in near-magic configuration, calculated from the calibrated lattice powers.
    The lattice ramps are linear in the setpoint voltage, i.e.\ in optical power, which appears as a square-root shape in trap frequency.
    The time axis is not to scale: durations of holds are given at the top and those of ramps at the bottom.
    During refocusing (hatched), the atoms are released from the lattices into a light sheet (trap frequency of $1.33\kHz$) for a quarter period $T/4$ and then recaptured.
    The block from molasses to refocusing is performed twice, with $50\ms$ of molasses in the first round and $10\ms$ in the second.
    For the second round, the wait preceding molasses includes a $50\ms$ magnetic field ramp, which in the first round is concurrent with the lattice ramp up.
    A recooled 2D sample is ready $1.35\s$ after the end of the MOT loading (arrow and dashed line).
    It is then imaged in eight $1\s$ exposures with RSC on.
    cMOT: compressed MOT; CSC: clock sideband cooling, only along the vertical axis (V) during refocusing and along all three axes after atoms are refocused into a single 2D plane; RSC: Raman sideband cooling; 399: imaging light on the \sS{0} $\to$ \sP{1} transition.}
\label{fig:sequence}
\end{figure*}

Figure~\ref{MT-fig:refocusing}(e) of the main text shows the sequence.
Starting from a MOT, we transfer the atoms into the lattice.
Two rounds of cooling and refocusing then bring them into a single layer, which we cool again and image while applying Raman sideband cooling (RSC).
All data in the main text use the near-magic configuration, with the three lattices polarized along $z$, except the explicitly non-magic data of Sec.~\ref{MT-sec:fov}.
Likewise, discussion in this section assumes the near-magic configuration, whose detailed sequence is shown in Fig.~\ref{fig:sequence}. The last paragraph describes how the non-magic experiments differ.

As in our previous work~\cite{Kroeze_Isotope-Agnostic_2025}, we start from a 3D MOT addressing the \sS{0} $\to$ \tP{1} transition.
The near-magic imaging data use MOT loading times of $60$, $100$ or $150\ms$ to vary the atomic density, and $200\ms$ for the image in Fig.~\ref{MT-fig:Exp_apparatus}(c) of the main text.
The other measurements use at least $150\ms$ for a stronger atomic signal: $150\ms$ for the absorption images of Fig.~\ref{MT-fig:refocusing}(a) and (c) of the main text, $200\ms$ for those at the other refocusing times in Fig.~\ref{fig:refocusing_time}, $500\ms$ for the clock sideband thermometry and $1\s$ for the alignment of the sheet.
Due to the significant light shift of the \tP{1} states in the vertically polarized $759\nm$ clock-magic lattice, a large lattice loading rate requires a reduction in the lattice depth during loading compared to horizontally polarized lattice configuration described in~\cite{Kroeze_Isotope-Agnostic_2025}.
We therefore load the compressed MOT into horizontal lattices of depth 270 and 340\,$E_\text{rec}$ corresponding to trap frequencies of $2\pi\times65$ and $2\pi\times72$\,kHz, and we then quickly ramp up to a deep 1D vertical lattice of about 6200\,$E_\text{rec}$ ($\omega_z = 2\pi\times54$\,kHz), where $E_\text{rec} = h \times 2.0\ \text{kHz}$ is the recoil energy of the retro-reflected $759\nm$ lattice light.
The 2D lattice also captures atoms in the wings of each horizontal 1D lattice, beyond the region where the two beams cross.
Holding the atoms in the vertical lattice alone for $15\ms$ releases these atoms.

After ramping the lattices up to trap frequencies of $(\omega_x,\omega_y,\omega_z)=2\pi\times(152, 182, 54)\kHz$, we further cool the atoms in two stages.
In-lattice molasses with five MOT beams (two horizontal counter-propagating pairs and one beam from below) lasts $50\ms$ before the first refocusing and $10\ms$ before the second.
Clock sideband cooling (CSC) of \ybf atoms along the vertical axis follows, as described in detail in Ref.~\cite{Kroeze_Isotope-Agnostic_2025}, and takes about $200\ms$ in each round.

To refocus atoms into a single layer of the vertical lattice, we ramp to a shallow vertical 1D lattice (about 140\,$E_\text{rec}$, $\omega_z = 2\pi\times8\kHz$), ramp up a $532\nm$ light sheet, release the atoms into the sheet for a quarter of its trap period $T/4=188\us$, and quench the 3D lattice back on to the depths of the molasses stage to recapture them (discussed in more detail in Sec.~\ref{sec:refocusing}).
We refocus twice to place a larger fraction of the atoms in the central layer, and repeat the two cooling stages between the refocusing steps, since the release and the recapture require a low motional state.

Once in the single layer, $100\ms$ of RSC takes the place of the molasses and precedes CSC on all three axes, which takes about $330\ms$ in total.
RSC preserves more atoms than molasses, since the former achieves a lower temperature before the start of CSC.
The vertical CSC now operates at a fixed frequency instead of the sweep that the layer-to-layer differences of the 3D lattice require.
The frequency of the horizontal CSC cooling pulses is still swept to cover the variation of the sideband frequencies across the Gaussian envelopes of the horizontal lattice beams~\cite{Kroeze_Isotope-Agnostic_2025}.

Finally, we image on the \sS{0}~$\to$~\sP{1} transition.
Rather than using simultaneous molasses cooling to improve the signal as we did in our previous work~\cite{Hohn_Determining_2026,Kroeze_Isotope-Agnostic_2025}, we use RSC here to achieve high pinning fidelity in the microscope.
The four Raman beams and the optical pumping (OP) beam on the \sS{0}~$\to$~\tP{1} transition stay on throughout the imaging, with the lattice at trap frequencies of $2\pi\times(188, 182, 54)\kHz$.
The $30\Gauss$ quantization field is large enough to minimize undesired transitions driven by the OP beam.
In the $759\nm$ potential, the magic angle for the OP transition to \tP{1} $\ket{F'=3/2,m_{F'}=-1/2}$ is about 17 degrees~\cite{Lis_Midcircuit_2023}.
We utilize 15 degrees as this optimizes the pinning fidelity in our microscope.

For the non-magic data of Sec.~\ref{MT-sec:fov}, all three lattices are polarized in the horizontal $xy$-plane.
The pinning data use a MOT loading time of $50\ms$, and those illustrating OP frequency dependence (Fig.~\ref{MT-fig:OP_dependence}c) use $100\ms$.
We quench the 3D lattice on to trap frequencies of $2\pi\times(129, 146, 54)\kHz$ at the start of the MOT compression and ramp to $2\pi\times(147, 182,54)\kHz$ for the $40\ms$ molasses before each refocusing.
The vertical CSC that follows takes about $160\ms$ in each round.
After the second refocusing, $40\ms$ of molasses replaces the RSC and CSC of the single layer.
During the imaging, the lattice is at $2\pi\times(189, 182, 54)\kHz$ and the $30\Gauss$ field points along $z$.

\section{Experimental setup}
\label{sec:setup}
\textit{Lattice laser beams:} Three independent laser beams form the 3D clock-magic lattice.
Two retro-reflected 1D lattices along the $x$ and $y$ axes provide the 2D horizontal confinement.
We focus these lattices onto the atoms with waists of approximately $40\um$.
Two interfering laser beams from the side provide the vertical confinement.
A K{\"o}sters prism generates them from a single beam.
The beams have a half-opening angle of $\theta = 9.75^\circ$, generating vertical layers spaced by approximately $2.2\um$.
The vertical lattice beams are elliptical, with waists measuring $26.6\um$ and $8.7\um$ with the long axis in the $xy$ plane.
With these parameters, the vertical lattice potential admits a maximum of 5 trapped layers~\cite{Kroeze_Isotope-Agnostic_2025}.

\textit{Raman beams:} We drive 3D RSC with four $556\nm$ Raman beams from a single laser.
One comes vertically from the top, and three propagate in the $xy$ plane: the first one along $x$, the second is about $12^\circ$ to $y$ and the third at about $45^\circ$ between $x$ and $y$.
The three horizontal beams are polarized along $z$, and the vertical beam is $\sigma^+$-polarized.
Each horizontal beam forms a Raman pair with the vertical beam.
Two pairs address the horizontal axes and the third addresses the vertical axis.
The four beams have similar design waists of about $250\um$ and a power of $0.9\mW$ each during imaging.
The horizontal beams are detuned by $140$, $170$ and $205\kHz$ from the vertical beam, empirically found to optimize cooling. %

\textit{Raman laser:} We generate the $556\nm$ light for the Raman beams by frequency doubling a TOPTICA TA Pro at $1112\nm$ in a PPLN waveguide (NTT Electronics, WH-0556-000-A-B-C-M).
For frequency stabilization we detect a beatnote signal between this doubled light and the $556\nm$ laser used for the MOT, molasses cooling and optical pumping, which itself is locked to an ultra-low-expansion (ULE) cavity.
We use a modified version of the EV-ADF4108EB1Z evaluation board~\cite{Appel_Versatile_2009,Bezzo_Towards_2024}, which is originally a phase-locked-loop-based frequency synthesizer, to act as a frequency comparator of the beatnote to a reference frequency.
The output of the frequency comparator provides an error signal, which we feed back to the Raman laser to stabilize its frequency.
We split the Raman laser into four beams with four independent acousto-optic modulators, which control the frequency and intensity of each beam independently.
We choose a blue detuning of $1\GHz$ from the \tP{1} ($F'=3/2$) level to ensure that the Raman beams do not introduce any additional heating during imaging while still having a sufficiently large two-photon Rabi frequency.
Damped-cosine fits to the Rabi oscillations on the carrier give $\Omega/2\pi = 5.23(4)$ and $5.13(4)\kHz$ for the two horizontal pairs and $11.37(6)\kHz$ for the vertical pair, where the uncertainties are fit errors.

\textit{Optical pumping beam:} We use the top $\sigma^-$-polarized MOT beam for optical pumping during RSC.
It co-propagates with the vertical Raman beam.
The optical pumping beam has a design waist of $4.78\mm$ and a total power of $100\uW$ during imaging, which corresponds to twice the saturation intensity of the optical pumping transition~\cite{Kroeze_Yb_2025}.
When doing RSC on its own, a reduced power of $40\uW$ is used.

\textit{Light sheet:} A tightly focused $532\nm$ beam enables the momentum refocusing technique discussed in the main text.
The beam has a waist of $13\um\times50\um$, with the short axis aligned with $z$.

\textit{Imaging beam:} A $399\nm$ beam propagates at an angle of roughly 45 degrees to both the $x$ and $y$ axes, and counter-propagates with one of the Raman beams.
It is linearly polarized in the horizontal plane.
The beam has a waist of $1.63\mm$ and a peak intensity of about $6\uW/\cm^2$ at the atoms, which corresponds to $0.01\%$ of the saturation intensity of the transition it addresses~\cite{Kroeze_Yb_2025}.

\textit{Imaging system:} We mount the objective (Special Optics) on a 5-axis stage, which lets us align it precisely with respect to the atomic plane.
Together with a $1\m$ lens, the objective forms a 1:40 imaging system.
A qCMOS camera (Hamamatsu ORCA Quest) with a quantum efficiency of $80\%$ at $399\nm$ detects the signal.
A bandpass filter centered at $399\nm$ (Thorlabs FBH05400-10) in front of the camera removes stray light.

\section{Matter-wave refocusing using the light sheet}
\label{sec:refocusing}
\subsection{Design and alignment of the light sheet}
The peak intensity of an elliptical Gaussian beam is given by
\begin{equation}
    I_0 = \frac{2 P}{\pi w_\text{H} w_\text{V}},
\end{equation}
where $P$ is the total power of the beam, and $w_\text{H}$ and $w_\text{V}$ are the horizontal and vertical beam waists, respectively.
Such a beam creates a trapping potential for atoms given by
\begin{equation}
    V = -\alpha I,
\end{equation}
where $\alpha = \mathrm{Re}(\tilde\alpha)/(2\epsilon_0 c)$ is the light shift per unit intensity, with $\tilde\alpha$ the polarizability of the atom at the wavelength of the beam.
For matter-wave refocusing, we are interested in the vertical trapping frequency of the light sheet, which follows from the trap depth $\alpha I_0$:
\begin{equation}
    \omega_\text{LS} = \sqrt{\frac{4\alpha I_0}{m w_\text{V}^2}} = \sqrt{\frac{8\alpha P}{\pi m w_\text{H} w_\text{V}^3}}\,. \label{vertf}
\end{equation}

\begin{figure}[h]
    \centering
    \includegraphics{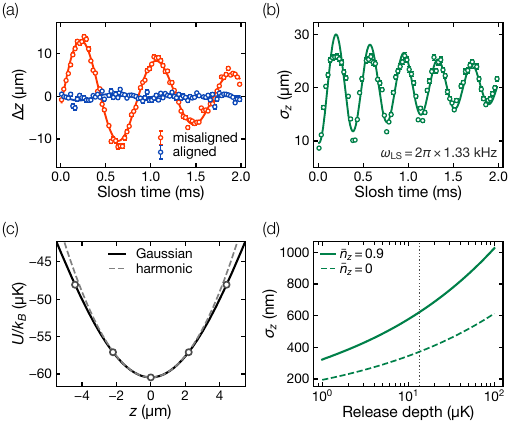}
    \caption{\textbf{Light sheet alignment and design.} (a) Vertical center of mass of the cloud in a misaligned (red) and an aligned (blue) sheet, each relative to its fitted offset.
    (b) Vertical width of the cloud in the aligned sheet, oscillating at twice $\omega_\text{LS}=2\pi\times1.33(1)\kHz$.
    Points and error bars in (a) and (b) are the values and errors of 2D Gaussian fits to side absorption images taken after a $1\ms$ time of flight.
    Each point is a single image for the aligned sheet and the average of five repetitions for the misaligned one.
    Lines are damped-cosine fits.
    (c) Vertical potential of the light sheet at typical operating conditions, calculated from the measured $\omega_\text{LS}$ (solid), and its harmonic approximation (dashed), with the five loaded layers (circles).
    (d) Calculated size of the refocused wave packet in this sheet against the release depth, for $\bar{n}_z=0.9$ (solid) and the motional ground state (dashed).
    Dotted line: our release depth, $\approx14\uK$.}
    \label{fig:sloshing}
\end{figure}

We design a highly elliptical beam (light sheet), with the short axis aligned with the vertical direction, as the vertical trapping frequency scales as $w_\text{V}^{-3/2}$.
In principle, tightly focusing the horizontal direction would increase the peak intensity, but we instead use a beam extent wider than the atomic cloud to mitigate spatial inhomogeneity in the trapping potential.
We choose a design aspect ratio of $w_\text{H}/w_\text{V} = 5$ by using two cylindrical lenses with focal lengths of 500 mm and 100 mm, and the atom cloud is positioned at the focus of both lenses.
The waists of the light sheet are measured to be $w_\text{H} = 50\um$ and $w_\text{V} = 13\um$, a real aspect ratio of about $4$, and we typically use a power of $P = 1$ W, which gives a calculated vertical trapping frequency of $2\pi\times1.29\kHz$.
Figure~\subfigref{sloshing}{c} shows the vertical potential of the sheet over the loaded layers.
The outer layers sit where the potential is softer than its harmonic approximation, so atoms released there have a longer period and reach the center after $T/4$, where $T=2\pi/\omega_\text{LS}$.

As described in the main text, releasing the atoms from a shallower vertical lattice minimizes the wavepacket expansion during the evolution in the light sheet [Fig.~\subfigref{sloshing}{d}], so we release the atoms from a vertical lattice with a depth of $\approx14\uK$ ($\omega_z\approx2\pi\times8\kHz$).
For the atoms of every layer to end up in the central one, the refocused wave packet has to stay well below half the layer spacing, $d/2\approx1.1\um$.
At our release depth, the measured $\bar{n}_z=0.9(1)$ gives a calculated size of $0.62(2)\um$, with the uncertainty propagated from $\bar{n}_z$, against $0.37\um$ in the motional ground state [Fig.~\subfigref{sloshing}{d}].
Instead of quenching the light sheet on at the time of release, we ramp it up simultaneously with  the vertical lattice ramp over $50\ms$, and quench it off $10\ms$ after the end of the ramp.

To estimate how many atoms each round of refocusing leaves outside the central layer, we simulate thermal wave packets with $\bar{n}_z=0.9$ that are released from the $14\uK$ deep lattice into the Gaussian potential of the sheet, and count the atoms farther than $d/2$ from the center after $T/4$.
On the axis of the sheet, this leaves $8\,\%$ of the atoms released in the central layer outside it, $9\,\%$ of those from one layer away and $25\,\%$ of those from two layers away.
For the five loaded layers of Fig.~\ref{MT-fig:refocusing}(b) of the main text, about $88\,\%$ of the atoms are in the central layer after one round and $92\,\%$ after two, while a third round would add less than one percentage point.
These values are lower away from the axis, where the sheet is weaker, and if the sheet is not centered on the middle layer: an offset of $0.5\um$ lowers both to about $82\,\%$, since a second round does not correct it.

The light sheet is aligned onto the atoms by studying the sloshing dynamics of the atoms in the light sheet trap.
The sloshing dynamics are detected using absorption imaging from a side window after a $1\ms$ time of flight, and we fit the atomic cloud to a 2D Gaussian distribution from which we extract the vertical position and width of the cloud.
If the light sheet is not perfectly aligned onto the atoms, the center of mass of the cloud will oscillate vertically, as shown in Fig.~\subfigref{sloshing}{a}.
We fine-tune the alignment of the sheet using a motorized mount for the last mirror before the glass cell.
To determine the trap frequency of an atom in the light sheet, we measure the breathing mode of the cloud in the potential, corresponding to the oscillations of the vertical width, where the trap frequency of a single atom is half of the breathing frequency.
A damped-cosine fit gives $\omega_\text{LS}=2\pi\times1.33(1)\kHz$ [Fig.~\subfigref{sloshing}{b}], where the uncertainty is the fit error.

\subsection{Characterization of the refocusing fidelity}
We obtain the layer populations from the magnified absorption images described in Sec.~\ref{MT-sec:preparation} of the main text.
Each image is the average of $100$ experimental repetitions.
We subtract from each pixel row its average over columns more than $250\um$ to the left and right of the region shown in Fig.~\ref{MT-fig:refocusing}(a) and (c) of the main text, far from the cloud.
Integrating the optical density horizontally over that region gives a vertical profile $D(z)$, which we fit with one Gaussian per layer on a constant offset,
\begin{align}
    D(z) &= D_0 + \sum_{k=-2}^{2} A_k \exp\left[-\frac{(z-\zeta_k)^2}{2\sigma^2}\right], \\
    \zeta_k &= c_0 + c_1 k + c_2 k^2 + c_3 k^3.
\end{align}
Here, $k$ counts the layers from the brightest one, $A_k\geq0$ and $\zeta_k$ are the amplitude and the center of layer $k$, and all layers share the width $\sigma$.
The layers are equally spaced in the lattice, but the anharmonicity of the sheet makes the magnification depend on the starting position.
The terms quadratic and cubic in $k$ account for the resulting uneven spacing in the image.
We drop the layers whose fitted amplitude is less than 3 times its standard error from the fit.
Since all the Gaussians share the same width, the population fraction of layer $k$ is $A_k/\sum_{k'}A_{k'}$, with the sum over the remaining layers.

Prior to refocusing, the fit places $32(3)\,\%$ of the atoms in the central layer.
For the refocused cloud, this number increases to $95^{+5}_{-6}\,\%$.
These values and their uncertainties are the mean and the standard deviation of a bootstrap over the shots, truncating the upper error at $100\,\%$.

\begin{figure}[h]
    \centering
    \includegraphics{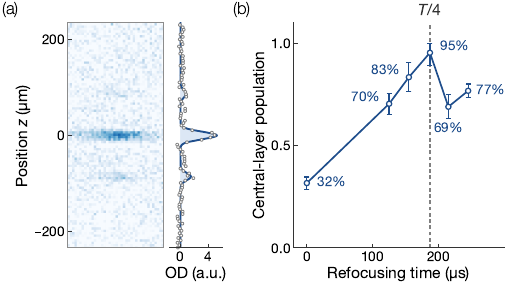}
    \caption{\textbf{Refocusing fidelity versus refocusing time.} (a) A badly refocused cloud, at a refocusing time of $125\us$, cropped and drawn exactly like Fig.~\ref{MT-fig:refocusing}(a) of the main text, with the same color scale and axes.
    Points are the projected optical density, the line is the fit and the shaded areas are its layers.
    (b) Fraction of atoms in the central layer against the refocusing time, which is the same in both refocusing steps.
    Points and error bars are the mean and the standard deviation of bootstrapping over the shots, truncated at $100\,\%$, and the line connects the data to guide the eye.
    The vertical dashed line marks the quarter period of the sheet, $T/4=188\us$.
    The points at $0$ and $T/4$ are the clouds of Fig.~\ref{MT-fig:refocusing}(a) and (c) of the main text.}
    \label{fig:refocusing_time}
\end{figure}

Based on the light sheet's trap frequency measured above, we expect the matter-wave refocusing protocol to work best at the quarter period $T/4=188(1)\us$, which is what we use in the main text.
Here, we verify that this is indeed optimal, by scanning the refocusing time, i.e.\ the time the atoms spend in the sheet, for both refocusing steps.
The refocusing fidelity is extracted with the same fit and bootstrap as above, and shown in Fig.~\subfigref{refocusing_time}{b}.
If the lattice is quenched on too early, the outer layers are only partway to the center and the atoms end up spread over several layers, as is exemplified in Fig.~\subfigref{refocusing_time}{a} for a refocusing time of $125\us$.
In contrast, if the refocusing time is too long, atoms will have moved past the central layer.
Highest fidelity is achieved at $188\us$, which we utilize for the data presented in the main text.

\section{Lattice calibration and point spread function}
\label{sec:psf}
\subsection{Resampling onto the lattice}
\label{sec:resampling}
The encoder of the network halves the resolution four times along each image axis, which means that each bottleneck cell covers a fixed block of $16\times16$ input points.
For one cell to be one site, we upsample each image by bilinear interpolation.
We lay a grid of points over the camera image, with $16$ points per site along each of the two lattice vectors.
A site spans only about $3.3$ camera pixels, so most points fall between pixel centers, and each point takes the average of the four nearest pixels, weighted by their proximity.
Arranged in the order of the grid, these values form the resampled image, in which every site is a block of $16\times16$ pixels.
The grid is defined by the lattice vectors, which set its orientation and spacing, and lattice phases, which set its position relative to the camera frame.
The former are fixed over a dataset, whereas the latter are allowed to change from shot to shot, to account for any (thermal) drift.
Both are extracted from Gaussian fits to isolated atoms, as we now describe; the fits only place the grid and do not enter the interpolation.

We find the lattice vectors in Fourier space.
In dilute images, we fit isolated atoms with a 2D Gaussian and draw their sub-pixel centers as points on an empty image.
The summed moduli of the 2D Fourier transforms of these point images peak at the two reciprocal lattice vectors.
Fitting each Fourier peak with a 2D Gaussian and inverting the reciprocal basis gives the lattice vectors $\mathbf{a}_x$ and $\mathbf{a}_y$ along the lattice axes $x$ and $y$.
They have lengths of $3.2960(2)$ and $3.2967(4)$ pixels and make an angle of $89.98(2)^\circ$, with the standard deviations over four datasets as uncertainties.
Given the lattice spacing of $\lambda/2\approx379.65\nm$ and the camera's pixel size of $4.6\um$, this gives an imaging magnification of $39.940(3)$, which matches well with that expected from the focal lengths.

For the lattice phases, we express the atom centers of an image in lattice coordinates, $\mathbf{r}=u_x\mathbf{a}_x+u_y\mathbf{a}_y$ with the origin at the corner pixel of the image.
For each lattice direction $i=x,y$, the phase $\phi_i$ is the value that minimizes $\sum\sin^2[\pi(u_i-\phi_i)]$ over all atoms, which is the circular mean of the fractional coordinates.
The sites then lie at integer values of $u_i-\phi_i$, and we shift the grid so that each of them is at the center of its block of $16\times16$ points.
Across datasets, linear fits to the lattice phases against time give drifts between $0.001(2)$ and $0.016(2)$ sites per minute, with the fit errors in parentheses.

Reconstructing one image, from the camera frame to the occupations of $112\times112$ sites, takes about $50\ms$ on a desktop CPU (AMD Ryzen 7 9700X, median over 150 images), which is a twentieth of the $1\s$ exposure.
Two steps repeat a simple calculation many times, and we compile both to machine code with Numba~\cite{Lam_Numba_2015}: evaluating the Gaussian in the fits to about $70$ isolated atoms per image, and interpolating at about three million grid points.
The fits take about $15\ms$ and the interpolation about $2\ms$; most of the remaining time goes into the network.
As potential speed-ups, the lattice phases could also be read directly from the Fourier components of the image at the two reciprocal lattice vectors, without any fits; and the network could be run on a GPU.

\subsection{Point spread function}
We measure the imaging point spread function (PSF) from isolated atoms, meaning atoms with no other detected atom within $4$ sites, on the raw camera frames.
The atoms sit at different positions relative to the camera pixels, so aligning many atoms on their fitted centers gives the PSF with a resolution finer than one pixel.
We fit this PSF out to $3$ sites with a constant background plus an Airy pattern, integrated over each camera pixel to account for the finite pixel size.
The fit gives the effective NA and Airy radius of Sec.~\ref{MT-sec:imaging}.
We quote the spread between data sets fitted separately as the uncertainty, since it exceeds the fit error.

Figure~\ref{MT-fig:Imaging}(d) of the main text shows the PSF in the resampled images instead, which the network takes as input.
For the measured PSF, we average the resampled images around isolated atoms and subtract the residual background, measured more than $5$ sites away from the atom.
For the PSF of the network, we decode a bottleneck with a single occupied site and subtract the decoded image of an empty one.
In both, the occupied and empty sites take the median values that the encoder gives them in the data.

\section{Occupation reconstruction and pinning analysis}
\label{sec:reconstruction}
\subsection{Network and training}
\label{sec:network}
We assign the occupations with the convolutional autoencoder of Ref.~\cite{Impertro_Unsupervised_2023}, which takes the resampled images of Sec.~\ref{sec:resampling} as input and reduces each site $i$ to a single bottleneck value $s_i$.
We keep the $10\times10$ encoder kernels of Ref.~\cite{Impertro_Unsupervised_2023} and use $6\times6$ kernels in the decoder, matched to the extent of the PSF in the resampled images.
Training minimizes
\begin{equation}
    \mathcal{L}=\langle|\mathcal{I}'-\mathcal{I}|\rangle_\text{pixels}+\Lambda\,\langle 1-|\tanh s_i|\rangle_\text{sites},
\end{equation}
the mean absolute error of the output image $\mathcal{I}'$ against the input image $\mathcal{I}$ plus a penalty that drives every $\tanh s_i$ to $\pm1$, with $\Lambda=0.4$ for the near-magic network and $\Lambda=0.2$ for the non-magic one.
The loss leaves open which sign marks an occupied site.
We fix it after training from the correlation between the code and the image, which gives the bottleneck value $b_i=\pm\tanh s_i$ of Fig.~\ref{MT-fig:Imaging}, and count a site as occupied when $b_i>0$.

The near-magic network trains on $599$ experimental images alone.
Averaged over the region of uniform pinning (Sec.~\ref{sec:pinning}), the filling of these images ranges from $0.5\,\%$ to $8.1\,\%$.
For the non-magic data of Sec.~\ref{MT-sec:fov} of the main text, the training dataset for the corresponding network differs slightly.
It contains $400$ experimental images with fillings ranging from $1.4\,\%$ to $8.3\,\%$ across its region of uniform pinning.
In addition, we add $2000$ simulated images with fillings of $1\,\%$ to $60\,\%$, and during training we mirror the upsampled images, experimental and simulated, at random along the lattice axes.
To simulate an image, we place the measured point spread function of the resampled images on random sites and add realistic noise.
The occupations of the simulated images never enter the loss, so the training stays unsupervised.

We train both networks with the Adam optimizer~\cite{Kingma_Adam_2017} at a learning rate of $2\times10^{-4}$ and hold back $15\,\%$ of the images for validation.
Training starts with six epochs without the penalty ($\Lambda=0$).
We then raise $\Lambda$ every four epochs, in steps of $0.05$ for the near-magic network and $0.025$ for the non-magic one, until it reaches its final value.
From then on, we halve the learning rate whenever the validation loss has not improved for three epochs, and stop training once it has not improved for six.
A single jump to the full penalty saturates $\tanh s_i$, and larger steps can leave both classes on the same side of zero.
This happens for some initializations even with small steps, and we discard such networks.

Training runs on blocks of $24\times24$ sites.
The network is fully convolutional, so its weights do not depend on the input size.
Rebuilding the network with a flexible input size and copying the trained weights into it lets a whole image of any size pass through the network in one step.
The non-magic data of Sec.~\ref{MT-sec:fov} have their own background, lattice vectors and network.

\subsection{Pinning, hopping and loss}
\label{sec:pinning}
For each pair of consecutive exposures, we count the atoms in the first exposure $N$, the atoms still on their site in the second $N_\text{stay}$, the atoms gone from their site $N_\text{leave}$ and the newly occupied sites $N_\text{hop}$.
Pooling all pairs and shots gives the pinning fidelity $N_\text{stay}/N$, the hopping $N_\text{hop}/N$ and the loss $(N_\text{leave}-N_\text{hop})/N$, which sum to one.
Their uncertainties are standard deviations from a bootstrap over shots.
Figure~\ref{MT-fig:Imaging}(c) of the main text shows, for each exposure, the atoms that have stayed on their initial site in every exposure up to it, as a fraction of the atoms in the first exposure.
The error bars of its points are standard errors over shots.

\begin{figure}[h]
    \centering
    \includegraphics{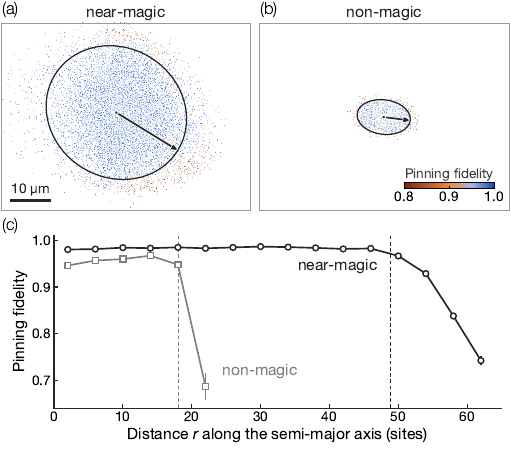}
    \caption{\textbf{Pinning fidelity across the cloud.} Pinning fidelity per exposure in the (a) near-magic and (b) non-magic configurations, at the same scale and from the same number of shots and exposures.
    Each dot marks a lattice site that held an atom in the first exposure of at least one of $100$ shots, drawn at a random position within the site to avoid moir\'e patterns.
    Its color gives the pinning fidelity over all pairs of consecutive exposures, pooled over blocks of $2\times2$ sites.
    Ellipses outline the regions of uniform pinning, and the arrows mark their semi-major axes.
    (c) Pinning fidelity versus position.
    Atoms are grouped by the semi-major axis $r$ of the rescaled ellipse that intersects their lattice site, and averaged over all shots.
    Dashed lines correspond to the regions illustrated in (a) and (b), and error bars are binomial standard errors.}
    \label{fig:pinning_maps}
\end{figure}

We define an elliptical region of uniform pinning in the same way for both configurations.
A site has uniform pinning if the pinning fidelity, pooled over the site and its $28$ neighbors within a distance of $3$ sites, is at most one percentage point below its value at the center of the cloud.
For fitting this region, we only count sites if at least $6$ of their $28$ neighbors held an atom in the first exposure of any of $100$ shots.
The region consists of the sites inside the ellipse, with free center, axes and orientation, that best matches the map of sites meeting both conditions by least squares.
In both configurations, the pinning fidelity is roughly constant inside the region and falls one percentage point below its central value at the edge [Fig.~\subfigref{pinning_maps}{c}], and the rates quoted in the main text are those of the sites inside.
The near-magic region defined as above contains $6729$ sites, and the non-magic one of Sec.~\ref{MT-sec:fov} contains $664$ sites, which we quote as about $7000$ and $700$ in the main text.

\subsection{Reconstruction fidelity}
\label{sec:fidelity}
To quantify the reconstruction fidelity $F$ without knowing the true occupations, we compare the reconstructions of different exposures of the same sample, extending the double-imaging method of Ref.~\cite{Impertro_Unsupervised_2023} to several exposures, where the dependence on their separation replaces the independent calibration of hopping and loss.
For two exposures $\Delta$ apart, we take the fraction $\delta(\Delta)$ of the sites occupied in either of them whose occupations changed, pooled over all such pairs and all shots inside the region of uniform pinning.
Reconstruction errors, at a rate $\varepsilon=1-F$ per atom and exposure, can occur in either exposure and make about $2\varepsilon$ of these sites differ, whatever the separation.
Hops and losses instead accumulate: if they change $p$ sites per atom in each exposure (one for a loss, two for a hop), they change about $p_\delta(\Delta)=p\,\Delta$ over $\Delta$ exposures.
When both effects are small, $\delta(\Delta)\approx2\varepsilon+p\,\Delta$.
This is the first-order form of the relation of Ref.~\cite{Impertro_Unsupervised_2023},
\begin{equation}
    F=\frac{1}{2}\left(1+\sqrt{\frac{1-2\delta(\Delta)}{1-2p_\delta(\Delta)}}\right),
\end{equation}
which leaves two unknowns, $F$ and $p$.
We solve it for the two shortest separations, where the fewest changes have accumulated: the measured $\delta(1)=2.35(4)\,\%$ and $\delta(2)=4.35(8)\,\%$ give $p=2.01(5)\,\%$ and $F=99.82(2)\,\%$.
At larger separations $\delta$ grows more slowly, as fewer atoms remain on their initial sites to change.
The uncertainties are standard deviations from a bootstrap over shots.

Restricting $\delta$ to the sites occupied in either exposure makes $F$ a fidelity per atom instead of per lattice site, which at our filling of a few percent would be dominated by empty sites.
Triplets of consecutive exposures give an independent check.
A site occupied in the exposures before and after but empty in between reveals a missed atom, at a rate of $0.12(1)\,\%$ per atom and exposure, and the reverse pattern bounds false detections to $0.04(1)\,\%$.
Together, these amount to $0.16(1)\,\%$ per atom and exposure, in agreement with $1-F=0.18(2)\,\%$.
Both methods detect only errors that change from one exposure to the next; a site misread in the same way in every exposure, such as an atom too dim to be detected in any of them, escapes both.

\subsection{Collected photons per atom}
\label{sec:photons}
The number of collected photons per atom comes from isolated atoms, selected as for the PSF of Sec.~\ref{sec:psf}, on the raw camera frames of the first exposure.
Around each atom, we sum the background-subtracted counts in a square of $15\times15$ camera pixels, $\approx\!4.5$ lattice sites on a side, centered on the pixel of the atom.
Atoms remaining in other layers of the vertical lattice can add out-of-focus light near the cloud, so we remove the mean counts per pixel in the ring of pixels around the square.
Averaging over the atoms and converting with the camera gain and the quantum efficiency gives the number of photons that reach the camera through the imaging system, about $130$ per atom in the $1\s$ exposure.
The objective ($\text{NA}=0.70$) covers $14\,\%$ of the full solid angle, so each atom scatters on the order of $1000$ photons per second.

\section{Thermometry methods}
\label{sec:Thermometry}
\subsection{Time-of-flight thermometry}
\label{sec:TOF}
We measure the temperature after the molasses with time-of-flight thermometry.
We switch off the lattice, take absorption images after a variable time of flight $t$, and fit the $e^{-1/2}$ radius of the density profile with ${\sigma(t)=\sqrt{\sigma_0^2+k_BTt^2/m}}$, where $\sigma_0$ is its initial width, $k_B$ the Boltzmann constant and $m$ the mass of \ybf.
This gives $9.6(1)\uK$ vertically and $15.2(2)\uK$ horizontally.
Their uncertainties combine the fit error with that of the magnification of the absorption images, which we calibrate on the free fall of the cloud.

\subsection{Clock sideband thermometry}
\label{sec:CSthermometry}
We measure the motional state along each lattice axis with sideband spectroscopy on the $578\nm$ clock transition and analyze the spectra as in Ref.~\cite{Kroeze_Isotope-Agnostic_2025}: each spectrum is fitted with a Lorentzian carrier and two mirror-image asymmetric Voigt sidebands, and the amplitude ratio $r_i$ of the red to the blue sideband gives the ground-state fraction $1-r_i$ along axis $i$, or $\bar{n}_i=r_i/(1-r_i)$ for a thermal state.
The 3D ground-state fraction is $G=\prod_{i=x,y,z}(1-r_i)$.

Immediately prior to the first refocusing, spectroscopy gives $\bar{n}_z=0.9(1)$.
After the refocusing and the recooling, the red sidebands lay within the noise floor for every axis [Fig.~\ref{MT-fig:refocusing}(d) of the main text], and every fitted $r_i$ lies within one standard deviation of $r=0$, the edge of the physical range.
Near that edge, neither the error bar of the fit nor a bootstrap over the shots gives a meaningful uncertainty, since the fit returns exactly $r_i=0$ for many of the resampled spectra.
Instead, we scan each $r_i$ and refit the spectrum at every value with the other parameters free~\cite{Bates_Nonlinear_1988}, which gives the sum of squared residuals $S_i(r_i)$.
Assuming Gaussian noise of equal variance at all detunings, the likelihood estimate of that $r_i$ is proportional to $\exp(-\Delta\chi^2_i/2)$ with
\begin{equation}
    \Delta\chi^2_i(r_i)=\nu_i\,\frac{S_i(r_i)-S_i^\text{min}}{S_i^\text{min}},
\end{equation}
where $S_i^\text{min}$ is the minimum of $S_i$ and $\nu_i$ the number of degrees of freedom of the fit, so that $S_i^\text{min}/\nu_i$ estimates the noise variance.
We take the most likely value of each $r_i$, with the range where $\Delta\chi^2_i\leq1$ representing its uncertainty.
This gives $r_x=0.005^{+0.126}_{-0.005}$, $r_y=0.034^{+0.115}_{-0.034}$ and $r_z=0.009^{+0.041}_{-0.009}$, where all lower error bars end at $r_i=0$.
Multiplying the three $1-r_i$ results in $G=0.95^{+0.05}_{-0.17}$, where the lower error bar is propagated from the upper ones of the $r_i$ and the upper one ends at the physical limit $G=1$.

\bibliography{references_clean}